\documentclass[runningheads]{llncs}
\usepackage[T1]{fontenc}
\usepackage{graphicx}
\usepackage{hyperref}
\usepackage{color}

\usepackage{float}
\usepackage{longtable}  
\usepackage{booktabs}
\usepackage{tikz}
\usepackage{tcolorbox}
\usepackage{listings}
\usepackage{hyperref}
\usepackage{xurl}
\usetikzlibrary{arrows.meta, positioning, shapes.geometric}
\usepackage{amsmath}
\tcbuselibrary{listings, breakable}
\newtcblisting{promptbox}[1][]{
  breakable,
  colback=gray!8,
  colframe=gray!50,
  fonttitle=\bfseries,
  title=#1,
  listing only,
  listing options={
    basicstyle=\ttfamily\small,
    breaklines=true,
    breakatwhitespace=false,
    columns=fullflexible,
  }
}

\usepackage{xcolor}

\begin{document}
\title{Opening Wide, Moving Fast: Polymarket Spread Dynamics}
%

%
%
 \author{Carl Jörnell\inst{1}\thanks{C.~Jörnell and V.~Perez contributed equally to this work.} \and
 Vicente Perez\inst{1} \and
 Oriol Saguillo\inst{2}}
\authorrunning{C. Jörnell, V. Perez \& O. Saguillo}
 \institute{Lund University, School of Economics and Management, Lund, Sweden\\
  \email{\{ca7170jo-s,vi5236pe-s\}@student.lu.se} \and
 IMDEA Networks Institute, Madrid, Spain\\
 \email{oriol.saguillo@networks.imdea.org}}
%
\maketitle              
\begin{abstract}
Polymarket creates a new market for every event it lists, and each contract begins with an empty order book: no inherited orders, no assigned market maker, and no opening auction. Every contract therefore has a clear opening moment and
an early period during which its trading conditions are still forming. Using roughly 160{,}000 contracts created between October~2025 and March~2026, we study what it costs to trade in a market's first hours of life and how that cost
behaves across different kinds of events.

Over the first twenty-four hours of each market, the \emph{genesis window}, we measure how wide spreads start and how quickly they narrow, how much it actually costs to trade immediately, and how much of that cost stays with the liquidity provider versus reflecting the price moving afterwards. We compare these patterns across eight event categories. Trading costs are strongly category-dependent from the very first trade: sports markets open cheaply with deep, balanced books, while other categories open much wider and take longer to settle, with most of the narrowing happening within the first hour. Centrally, we document a \emph{dissociation}: ranking categories by how expensive they are to trade and by how much early trades move the price produces two orderings that do not agree. These are separate properties, not two views of the same thing.

\end{abstract}

\section{Introduction}

Prediction markets have moved from academic research into venues that price
billions of dollars in event contracts, and Polymarket is the largest of them.
Unlike a conventional exchange, Polymarket creates a brand new market every time
an event is listed. Each contract begins with an empty order book: no inherited
orders, no assigned market maker, and no opening auction. Trading begins the
moment one trader accepts a price another has posted. Every contract therefore
has a clear opening moment, a first trade, and an early period during which its
trading conditions are still forming. Because trades settle on the Polygon
blockchain, the full history of every market can be reconstructed.

Whoever trades first faces whatever prices the market happens to offer. The gap
between the best bid and the best ask, the spread, is the cost a trader who
wants to act immediately must accept, and in a market that has just opened it can
be wide. A second property is equally observable: just after an early trade, the
price sometimes barely moves and sometimes moves substantially in the direction
of the trade. How large the opening cost is, how quickly it falls, and how the
price behaves after early trades are all questions Polymarket's structure makes
answerable with data.

Existing Polymarket research has studied the 2024 election market, wallet-level
behaviour, wash trading, and venue-wide characteristics, but it has not measured
what it costs to trade in a market's first hours of life, nor compared that cost
across the kinds of events the venue hosts. This paper does both. Using roughly
160{,}000 contracts created between October 2025 and March 2026, we measure, over
the first twenty-four hours of each market, the quoted spread, the effective
half-spread paid by takers, and the split of that cost, once the price has
adjusted, into a realised half-spread (retained by the liquidity provider) and
price impact (reflected in subsequent price movement). We then compare these
measures across eight event categories: monetary policy, economy, geopolitics,
politics, elections, sports, crypto, and other.

The central finding is a mismatch. Ranking the categories by how expensive they
are to trade at the open produces one ordering; ranking them by how much the
price moves after early trades produces a different one. The two do not line up.
The cost of entering a newly opened market and the degree to which early trades
move the price are two separate properties, not two views of the same thing.
Documenting this dissociation, and setting out which established microstructure
explanations are consistent with it, is the main contribution of the paper. The
study measures and describes these patterns; it does not attempt to identify
which single force, informed trading, inventory risk, maker competition, or
platform incentives, produces them.

The paper is organised as follows. Section~\ref{sec:background} describes the institutional setting and develops the measurement framework. Section~\ref{sec:data} covers the data and sample. Section~\ref{sec:results} presents the results of our research questions. Section~\ref{sec:conclusion} conclusions.

\subsection{Contributions}
\label{sec:contributions}

We organise the analysis around three research questions, each comparing a trading-cost measure across the eight event categories over the first twenty-four hours of a market's life (the \emph{genesis window}).

\begin{description}
  \item[RQ1 (Posted liquidity).] How wide do spreads start, and how quickly do
    they narrow over the genesis window, and does this differ across categories?
  \item[RQ2 (Realised taker cost).] How much does it actually cost to trade
    immediately, and how does that cost differ across categories and over time
    within the genesis window?
  \item[RQ3 (Cost composition).] Of that cost, how much stays with the maker and how much reflects the price moving afterwards?

\end{description}

Our contributions are threefold. First, we provide the first systematic measurement of opening-phase trading costs on a prediction market, applying standard microstructure measures to roughly 160{,}000 Polymarket contracts created between October~2025 and March~2026. Second, we show that these costs are strongly category-dependent from the very
first trade: sports markets open near the tick floor with deep, balanced books, while non-sports categories open six to seven times wider with liquidity parked defensively away from fair value, and most compression occurs within the first hour. Third, and centrally, we document a \emph{dissociation}: ranking categories by opening cost (RQ1) and by post-trade price impact (RQ3) produces two orderings that do not agree. A category can open with a wide, defensive book yet show little subsequent price movement, while another opens at moderate width yet moves strongly after early trades. We set out which established microstructure mechanisms this pattern is consistent with, while stressing that the study is descriptive and does not identify a single causal channel.

\subsection{Related Work}
\label{sec:related}

\paragraph{Spread measurement and decomposition.}
The bid-ask spread is a central object in empirical microstructure: the cost a trader pays for immediacy~\cite{demsetz1968,madhavan2000}. We use four measures that build on one another. The quoted spread captures posted liquidity but can mis-state realised cost, since trades may execute inside the spread or walk the
book~\cite{lee1993,bessembinder2003}. The effective spread, anchored to executions, captures what traders actually pay. Huang and Stoll~\cite{huangstoll1996,huangstoll1997} decompose it into a realised spread (retained by the liquidity provider) and price impact (subsequent price
movement), separating trades that mainly pay for immediacy from those that move the price. These frictions reflect order-processing costs, inventory risk~\cite{amihudmendelson1980,hostoll1981}, and adverse selection against informed counterparties~\cite{glostenmilgrom1985,kyle1985}. Our measures separate the observable stages of the trading-cost process rather than isolating these structural channels.

\paragraph{Liquidity formation at openings.}
Newly opened markets do not begin in a steady state: liquidity is thin, participation is still forming, and early quotes reflect uncertainty about fair value. Work on conventional venues shows that early quotes are highly informative and that the opening phase can be isolated within a defined window, IPO debuts~\cite{aggarwalconroy2000}, auction openings and pre openings~\cite{madhavanpanchapagesan2000,biaishillionspatt1999}, and scheduled macroeconomic releases, around which spreads widen and then contract~\cite{flemingremolona1999}. Polymarket opens a contract with no underwriter, no auction, and no assigned market maker, but the central lesson holds: the early phase is where prices and liquidity form, and it can be studied within a window after opening.

\paragraph{Cross-market variation in liquidity costs.}
Spreads differ systematically across securities and environments. Adverse selection ties spread width to price impact through a single quantity, the share of informed order flow, so the simplest reading predicts that the two line up across markets~\cite{glostenmilgrom1985,kyle1985}. Inventory and hedging risk add a second channel: positions that are harder to offload demand wider compensation~\cite{jamesonwilhelm1992}. Market design is a third: tick size and trading rules shape the observed spread distribution~\cite{goldsteinkavajecz2000}.
A fourth is maker competition, which governs how strongly these frictions appear in quotes. Observed cross-sections can reflect several at once, and our category comparisons document where costs differ rather than attribute them to one channel.

\paragraph{Prediction markets and Polymarket.}
Prediction-market prices can aggregate dispersed
information~\cite{wolferszitzewitz2004}, though this reading requires assumptions
about trader beliefs and constraints~\cite{manski2006}. Most early work focused
on accuracy rather than microstructure. Recent Polymarket-specific research has
begun to close this gap: Tsang and Yang~\cite{tsangyang2026} apply standard
microstructure measures to the 2024 election market and document maturation;
Mitts and Ofir~\cite{mittsofir2026} find wallet-level patterns consistent with
informed trading in geopolitical and election markets; Sirolly et
al.~\cite{sirolly2025} show that raw volume is distorted by wash trading; and
Saguillo et al.~\cite{saguillo2025} document arbitrage deviations even in active
markets. Our trade data come from the dataset of Wang et
al.~\cite{wang2026}. None of this work measures how liquidity costs form during
the opening phase of newly created markets, or compares that formation across
event categories, the gap this paper fills.

\section{Background}
\label{sec:background}

Polymarket lists a contract for each real-world event that pays one USDC if a stated outcome occurs and zero otherwise, so its price can be read as an implied
probability~\cite{poly_prices}. Each outcome is a pair of complementary YES/NO tokens whose prices sum to one absent frictions; categorical events (e.g.\
multi-candidate elections) are implemented through the NegRisk framework and treated here as separate contracts at the token level~\cite{poly_negrisk}. Trading runs through a central limit order book in continuous mode: a trader either posts a resting order (acting as \emph{maker}, or liquidity provider) or executes against one (acting as \emph{taker})~\cite{poly_trading}. The minimum
tick is one cent for most markets, which is a hard lower bound on the observable quoted spread~\cite{poly_ticksize}. Crucially for our design, Polymarket pairs
off-chain order matching with on-chain settlement on Polygon, so every executed trade is permanently recorded and the full history of any market can be reconstructed~\cite{poly_trading}. This is the only feature of the venue's mechanics our analysis depends on; resolution occurs well after the genesis window and does not affect the trading-cost measures.

\subsection{Liquidity Rewards, Fees, and Maker Incentives}
\label{sec:incentives}

Because each Polymarket market must attract its own liquidity from scratch, the platform actively shapes maker behaviour through two distinct schemes. These schemes are part of the Polymarket environment in which every spread we measure is produced, and they bear directly on how the cross-category results should be read.

\paragraph{The liquidity rewards programme.}
The rewards programme pays makers a share of a per-market reward pool in proportion to the quality of their resting orders, with the score penalising distance from the midpoint: the closer to the midpoint a maker quotes, the larger the reward~\cite{poly_rewards}. Each market has a configured boundary, the \texttt{max\_incentive\_spread}, outside which orders earn no reward regardless of
size, and a \texttt{min\_incentive\_size} setting how large an order must be to count. Both parameters are set per market by Polymarket and are observable through the platform API. There is no platform-wide spread target: because the eligibility boundary is configured market by market, the strength of the incentive to quote tightly varies across markets and, potentially, systematically across categories.

\paragraph{Fee structure introduced during the sample period.}
 During the sample period Polymarket introduced two linked features: taker fees which fund maker rebates \cite{poly_fees}. These were launched and rolled out category by category rather than all at once, beginning with crypto and later extending to sports. Both apply only to markets deployed on or after their category's activation date, so a market opened before its category went live is unaffected for its entire life. Within the sample period, fees reached crypto and sports markets; the remaining categories were fee-free throughout.

\paragraph{How it works.}The taker on each fill pays a fee. The fees in each category are collected and pooled by the platform and category-specific share of that pool is redistributed daily as a rebate to the makers whose resting orders were filled, in proportion to their qualifying executed liquidity in that market. The rebate share is twenty percent in crypto and twenty-five percent in the other fee-enabled categories. Because the rebate is funded entirely by taker fees, a fee-free category generates neither.

\paragraph{Difference.}This rebate is distinct from the liquidity rewards programme described above. They differ in funding source and in what triggers payment. The rewards programme is funded by Polymarket from a fixed pool and pays makers for posting tight resting quotes near the midpoint, whether or not those quotes are ever filled. The rebate is funded out of taker fees and pays makers only when their resting orders are executed. A maker can earn rewards on an unfilled quote but earns a rebate only on a completed trade.

\paragraph{Implications for the analysis.}
Three points follow. First, the quoted spreads we measure are \emph{composite}: the rewards programme pulls quotes toward the midpoint within each market's configured boundary, so part of the cross-category dispersion in opening spreads may reflect differences in configured parameters or maker participation rather than event characteristics alone. We do not attempt to separate the reward channel from the other forces shaping liquidity. Second, the fee rollout affects only a limited part of the sample. The largest extension, Fee Structure~V2, went
live on 30~March~2026~\cite{poly_fees},one day after our sample endpoint of 29~March~2026, which is precisely why the window ends there: extending it would mix fee-active and fee-free markets for most categories. Within the sample, fees touch only the short-duration crypto markets we exclude as recurring microbets and a small subset of sports markets opened after 18~February~2026, so the
headline results are measured in an essentially fee-free environment. Third, persistently wide spreads remain informative despite these incentives: reward eligibility gives makers a reason to quote tightly but does not compel them, so a category that still opens wide, or compresses slowly, is empirically meaningful even when its cause cannot be assigned to event characteristics alone.

\section{Data}
\label{sec:data}

The analysis combines three sources, each capturing a different layer of Polymarket activity. Executed trades and the standing order book are recorded through separate channels, trades settle on-chain, while resting orders live in Polymarket's off-chain infrastructure and are not preserved in the trade record, so both an on-chain trade dataset and an order-book snapshot feed are required, together with category metadata.

\paragraph{On-chain trades.}
The matched trade record comes from the open Polymarket dataset of Wang et al.~\cite{wang2026}, released by the Shanghai Innovation Institute through the HuggingFace data repository and reconstructed from Polygon blockchain data. It spans the platform's inception to 31~March~2026. We use two of its files. The \texttt{markets.parquet} file provides a static snapshot of 734{,}790 markets (identifier, slug, question text, and resolution outcome where available). The \texttt{quant.parquet} file contains 568{,}590{,}741 normalised peer-to-peer trade records between 21~November~2022 and 31~March~2026, each carrying a
timestamp, executed price, quantity, wallet identifiers, and the linking market identifier. Every trade is represented from the YES-token perspective, which
makes prices and directions directly comparable across the two complementary outcome tokens without manual conversion.

\paragraph{Order-book snapshots from Dome.}
On-chain data records what executed but not the resting liquidity a taker faced, so quoted spreads, midpoints, and depth are built from the Dome API, a developer-infrastructure service that recorded Polymarket order-book states while markets were live and retained them after close~\cite{dome_api}. Two properties of Dome shape the entire spread analysis. First, each recorded state reports the best bid, the best ask, the depth available at each visible level, the midpoint, and a timestamp, enough to reconstruct the top of the book a taker traded against.
Second, and unlike a fixed-interval feed, \emph{Dome records a new state only when the observed order book changes}. This is not a sampling limitation but an
informational feature: the absence of a new snapshot is itself evidence that the book has not moved, so carrying the last observed state forward to a later timestamp preserves the true state of the book rather than interpolating one. Dome began recording on 14~October~2025 and was discontinued on 28~April~2026, after the end of our sample window. The order-book snapshot dataset is open sourced at
\url{https://huggingface.co/datasets/vpcapitano/polymarket-genesis-liquidity}. 

\paragraph{Category tags.}
Because market metadata already comes from \texttt{markets.parquet}, the Polymarket Gamma API~\cite{poly_gamma} is used only to attach the one-or-more
category tags Polymarket assigns to each market (e.g.\ politics, sports, crypto, geopolitics). These tags are the starting point for the classification into eight analytical categories: monetary policy, economy, geopolitics, politics, elections, sports, crypto\footnote{Recurring, mechanical crypto contracts, e.g., five minutes, fifteen minutes, or hour, are excluded from the crypto category, because they repeat continuously rather than marking a distinct information event, they are set aside along with other mechanical formats such as mention- and tweet-count markets.}, and other, built from a rule-based pass over the tags, a language-model review of borderline cases, and a manual audit, following each
market's \emph{resolving event} rather than the wording of its title.

\paragraph{Sample window and eligibility.}
The window runs from 17~October~2025 to 29~March~2026, the period both data sources cover: it starts a few days after Dome coverage begins and ends one day before the Fee Structure~V2 rollout (Section~\ref{sec:incentives}) and a month before the CLOB~v2 upgrade~\cite{poly_v2migration}, keeping the sample within a single, largely fee-free period. A contract is eligible if (i)~its first executed trade falls inside the window, we define market \emph{opening} as that first trade, denoted $T_0$; (ii)~it has at least one Dome state within the twenty-four-hour genesis window; and (iii)~it accumulated at least 5{,}000~USDC of cumulative volume. The volume filter serves two purposes: it kept data collection
feasible within the fixed window left by Dome's discontinuation, and it sets aside markets with almost no order-book activity, for which the spread measures would
carry little meaning. After these filters the universe falls from 497{,}506 to 162{,}342 contracts. Categorical events are treated as separate observations at the contract level, each with its own genesis window beginning at its own first trade. The analysis code is available at
\url{https://github.com/vpercap-rg/polymarket-genesis-liquidity}.

\begin{table}[t]
\centering
\caption{Key variables and their sources.}
\label{tab:data_dictionary}
\begin{tabular}{lll}
\hline
\textbf{Variable} & \textbf{Source} & \textbf{Description}\\
\hline
Trade timestamp     & Wang et al.\ (on-chain) & Execution time; minimum defines $T_0$\\
Trade price         & Wang et al.\ (on-chain) & Executed price, YES-token perspective\\
Trade quantity      & Wang et al.\ (on-chain) & Size of the executed trade\\
Wallet identifiers  & Wang et al.\ (on-chain) & Counterparty addresses\\
Market identifier   & Wang et al.\ (on-chain) & Links trade to market metadata\\
Question text       & \texttt{markets.parquet} & Market title, used in classification audit\\
Best bid / best ask & Dome API & Top-of-book quotes at a recorded state\\
Level depth         & Dome API & Quantity available at each visible level\\
Midpoint            & Dome API & Mean of best bid and best ask\\
Snapshot timestamp  & Dome API & Time of an order-book state change\\
Category tag        & Gamma API & Polymarket subject tag(s) per market\\
\hline
\end{tabular}
\end{table}

\section{Results}
\label{sec:results}

A few conventions apply throughout. Every reported number is a \emph{median}
across markets rather than a mean, because a small number of unusual markets
would otherwise dominate any average. We suppress any cell built from fewer than
thirty markets. The analysis is deliberately descriptive: we compare categories
by the size of the gaps between their medians and do not run significance tests.
Alongside the full sample we report a subset we call \emph{Type~A}: markets that traded actively enough early on for the spread measures to capture genuine price formation rather than a stale, untouched book. A market qualifies if it recorded more than ten trades in its first three hours and traded at least 1\% of its volume within the first 24 hours. When a pattern holds in this subset, it is not an artefact of dormant markets. Sample sizes vary from table to table for a given category because each measure has its own eligibility and trade-to-snapshot matching requirements.

One fact recurs in every table and every figure: \emph{sports sits at one extreme of essentially every distribution.} Because of that the more interesting story is the variation \emph{among the other
seven categories}. We organise the section around the 3 research questions: how wide markets open and how fast they tighten (RQ1), what it actually costs to
trade early (RQ2), and where that cost goes (RQ3).

At the other end, the other category is a residual bucket rather than a coherent event type: it aggregates markets from many unrelated subjects, so its medians should be read as a summary of a heterogeneous mixture rather than the signature of a single kind of event.

\subsection{How Wide Markets Open, and How Fast They Tighten (RQ1)}
\label{sec:rq1}

\paragraph{Opening spreads differ enormously across categories.}
At the very first trade, the median quoted spread runs from three cents in sports
to twenty-one cents in economy, a seven times gap (Table~\ref{tab:opening_full}, Left).
Sports is in a class of its own, but the non-sports categories do not share a
common level either. They fall into three bands: politics and geopolitics open
tightest (8--10~\textcent), monetary policy, elections, and ``other'' sit in the
middle (13--14~\textcent), and crypto and economy open widest (19--21~\textcent). Restricting to Type~A markets lowers every non-sports level, in some cases by half, but
leaves the ordering essentially intact (Table~\ref{tab:opening_typea}, Right). So the
wide full-sample numbers are partly inflated by dormant markets, but the
\emph{spread between categories} is not. Opening liquidity is category-specific,
not a single venue-wide constant.

\begin{table}[h!]
  \centering
  \caption{Opening spread by market category. Left: full sample. Right: Type~A.}
  \label{tab:opening_full}
  \begin{minipage}{0.48\textwidth}\centering
  \begin{tabular}{lrr}
    \toprule
    Category & $N$ & Open (\textcent) \\
    \midrule
    Monetary policy & 111      & 13.0 \\
    Economy         & 201      & 21.0 \\
    Geopolitics     & 1{,}403  & 10.0 \\
    Politics        & 605      & 8.0  \\
    Elections       & 771      & 13.0 \\
    Sports          & 25{,}357 & 3.0  \\
    Crypto          & 565      & 19.0 \\
    Other           & 1{,}801  & 14.0 \\
    \bottomrule
  \end{tabular}
  \end{minipage}\hfill
  \begin{minipage}{0.48\textwidth}\centering
  
  {}\label{tab:opening_typea}%
  \begin{tabular}{lrr}
    \toprule
    Category & $N$ & Open (\textcent) \\
    \midrule
    Monetary policy & 56       & 7.0  \\
    Economy         & 108      & 10.5 \\
    Geopolitics     & 1{,}133  & 7.0  \\
    Politics        & 516      & 7.0  \\
    Elections       & 437      & 10.0 \\
    Sports          & 19{,}309 & 3.0  \\
    Crypto          & 404      & 15.0 \\
    Other           & 1{,}195  & 11.0 \\
    \bottomrule
  \end{tabular}
  \end{minipage}
\end{table}

\begin{figure}[h!]
  \centering
  \setlength{\tabcolsep}{1pt}\renewcommand{\arraystretch}{0}%
  \begin{tabular}{@{}cc@{}}
    \includegraphics[width=.42\textwidth]{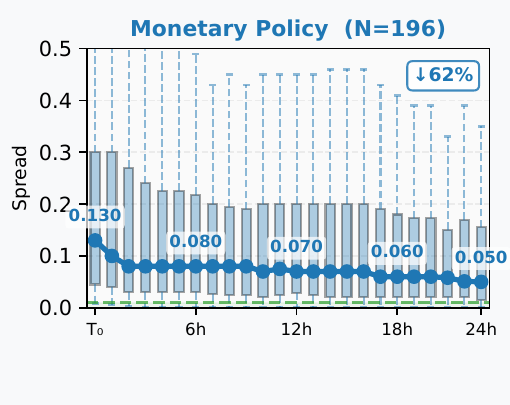} &
    \includegraphics[width=.42\textwidth]{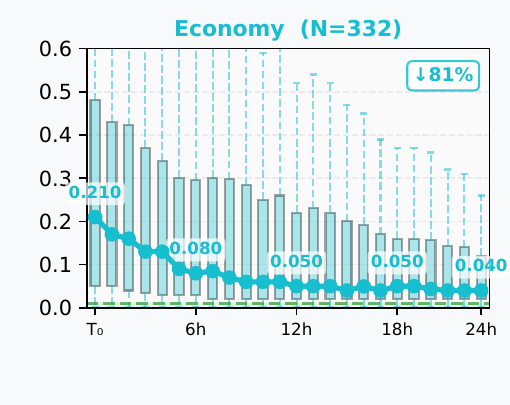} \\
    \includegraphics[width=.42\textwidth]{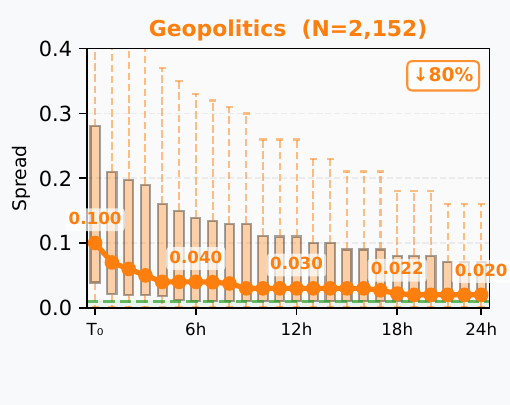} &
    \includegraphics[width=.42\textwidth]{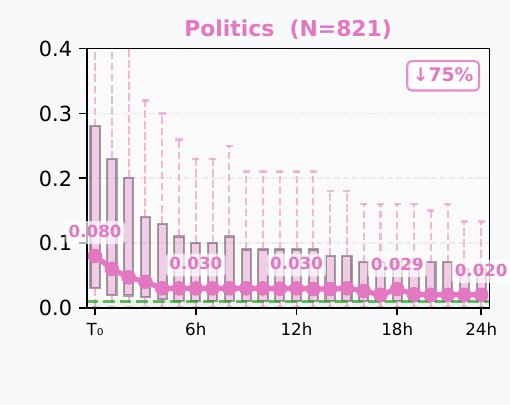} \\
    \includegraphics[width=.42\textwidth]{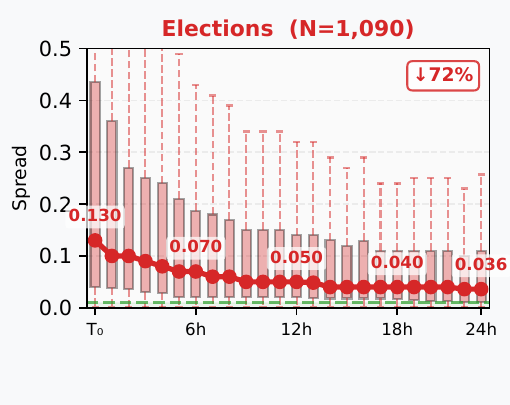} &
    \includegraphics[width=.42\textwidth]{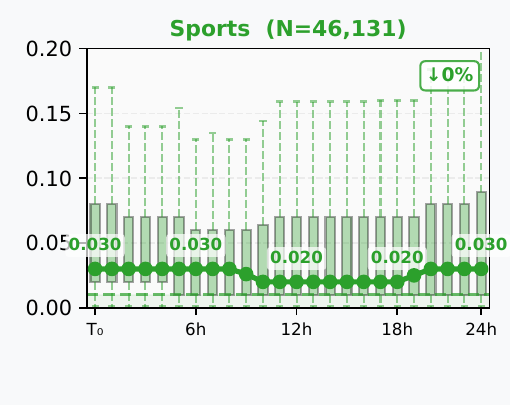} \\
    \includegraphics[width=.42\textwidth]{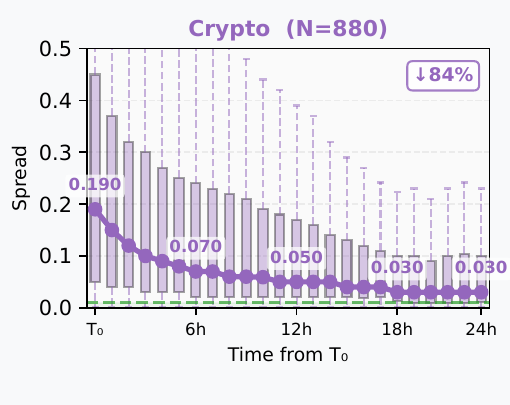} &
    \includegraphics[width=.42\textwidth]{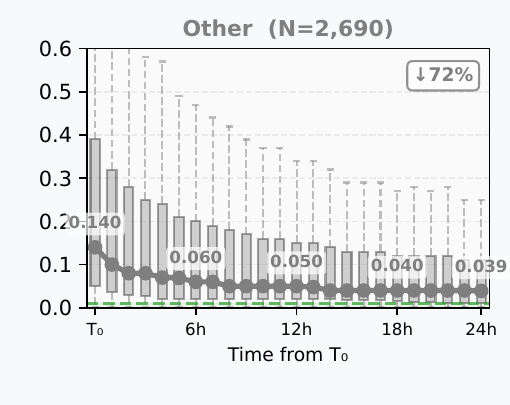} \\
  \end{tabular}\\[2pt]
  \includegraphics[width=.5\textwidth]{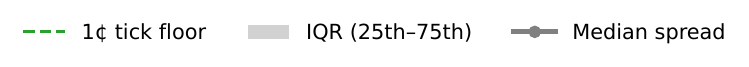}
  \caption{Bid--ask convergence from $T_0$ by category. Bars show the 25th--75th percentile range, the solid line
  the median, the dashed line the one-cent tick floor; corner percentages denote
  proportional compression from $T_0$ to 24h.}
  \label{fig:convergence_full}
\end{figure}

\paragraph{Whatever a market opens at, most of the tightening happens fast.}
By six hours, the non-sports categories have shed roughly half to two-thirds of
their opening spread; by twenty-four hours, every category except sports sits
between two and five cents (Fig.~\ref{fig:convergence_full},
Tables~\ref{tab:abs_compression}). The genesis window
is therefore not a slow, steady flattening, it is a sharp drop in the first few
hours followed by a long, quiet tail. The categories tied to scheduled events
(elections, monetary policy) tighten the most gradually, which fits a reading in
which the market waits for an announcement before settling on a price.

\begin{table}[h!]
  \centering
  \caption{Spread compression by category (full sample): absolute}
  \label{tab:abs_compression}
  \small\setlength{\tabcolsep}{4pt}
  \begin{tabular}{lrrrrrr}
    \toprule
    Category & $N$ & $T_0$ & 6h & 12h & 18h & 24h \\
    \midrule
    Mon.\ pol.\ & 196      & 13.0 & 8.0 & 7.0 & 6.0 & 5.0 \\
    Economy     & 332      & 21.0 & 8.0 & 5.0 & 5.0 & 4.0 \\
    Geopol.\    & 2{,}152  & 10.0 & 4.0 & 3.0 & 2.2 & 2.0 \\
    Politics    & 821      & 8.0  & 3.0 & 3.0 & 2.9 & 2.0 \\
    Elections   & 1{,}090  & 13.0 & 7.0 & 5.0 & 4.0 & 3.6 \\
    Sports      & 46{,}131 & 3.0  & 3.0 & 2.0 & 2.0 & 3.0 \\
    Crypto      & 880      & 19.0 & 7.0 & 5.0 & 3.0 & 3.0 \\
    Other       & 2{,}690  & 14.0 & 6.0 & 5.0 & 4.0 & 3.9 \\
    \bottomrule
  \end{tabular}
\end{table}

Sports is the apparent exception, but its near-zero compression is mechanical
rather than economic: it opens at three cents, already a hair above the one-cent
tick floor, with almost no room left to move. The Type~A view sharpens the rest
of the picture (Fig.~\ref{fig:convergence_typea}): every non-sports category
converges to a median near two cents by hour twenty-four, despite starting
anywhere from seven to fifteen.

\begin{table}[h!]
  \centering
  \caption{Order-book structure at $T_0$ by category. Spread in probability units;
  top-ask size in contracts; extreme ask is the share of top-ten ask depth at
  $\geq 0.90$; stub is the share of markets with best ask $\geq 0.85$ and best
  bid $\leq 0.15$.}
  \label{tab:t0_structure}
  \begin{tabular}{lrrrrr}
    \toprule
    Category & $N$ & Spread & Top-ask size & Extreme ask & Stub \\
    \midrule
    Monetary policy & 192      & 0.30 & 40  & 75.6\% & 9.9\%  \\
    Economy         & 305      & 0.34 & 32  & 68.3\% & 10.2\% \\
    Geopolitics     & 1{,}811  & 0.32 & 50  & 80.0\% & 15.3\% \\
    Politics        & 734      & 0.35 & 41  & 88.3\% & 20.3\% \\
    Elections       & 1{,}076  & 0.34 & 33  & 67.6\% & 16.3\% \\
    Sports          & 45{,}838 & 0.05 & 171 & 23.9\% & 5.1\%  \\
    Crypto          & 881      & 0.34 & 73  & 91.9\% & 15.2\% \\
    Other           & 2{,}498  & 0.36 & 37  & 75.9\% & 17.8\% \\
    \bottomrule
  \end{tabular}
\end{table}

\emph{Why do the non-sports categories open so wide?}
The answer is in the \emph{shape} of the opening book
(Table~\ref{tab:t0_structure}). A non-sports market is not empty, it has
visible resting liquidity, but that liquidity is parked defensively, far from
fair value, where it fills only at prices that punish the taker. Three numbers
make the contrast concrete. The median opening spread is about five cents in
sports against thirty-plus cents in every non-sports category. Sports shows a
median of 171 contracts resting at the best ask, versus just 32--73 elsewhere.
And only a quarter of the visible sports ask-side depth sits at extreme prices
(at or above 0.90), against two-thirds to over ninety percent in the non-sports
categories. In short, sports opens with a deep, balanced book sitting near fair
value, while the others open with their liquidity pushed out toward the edges.

\paragraph{Does that opening spread actually cost the first trader anything?}
It does, it is a real bill, not a number on a screen. The median first trade in
every category executes at exactly the price the visible book implies, an
execution ratio of 1.00 (Table~\ref{tab:exec_ratio}, Fig.~\ref{fig:exec_ratio}).
The typical first taker pays precisely what the posted spread says they will. The
dispersion in opening spreads documented above therefore translates almost
one-for-one into a dispersion in what the first real trader actually pays.
\subsection{What It Costs to Trade Early, and for How Long (RQ2)}
\label{sec:rq2}

\begin{figure}[h!]
  \centering
  \includegraphics[width=0.7\textwidth]{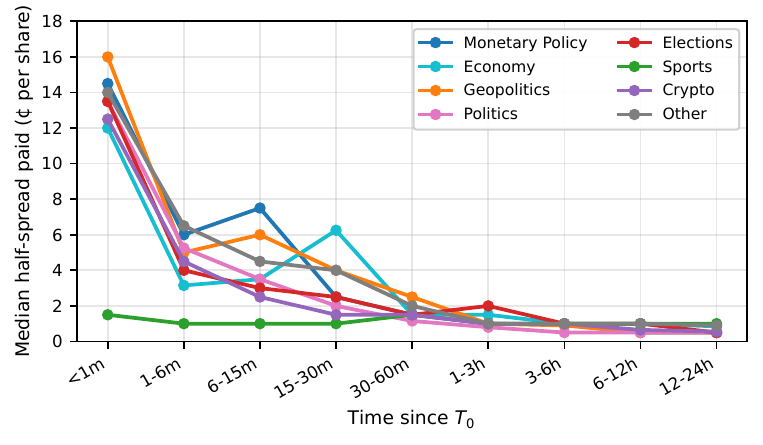}
  \caption{Median effective half-spread paid by takers (cents per share) across
  nine time buckets over the first 24 hours after $T_0$, by category.}
  \label{fig:eff_halfspread}
\end{figure}

The cost of being early starts brutal and then collapses. Measured as the
\emph{effective half-spread}, what a taker actually pays per share, relative to
the prevailing midpoint, execution costs fall by roughly a factor of ten over
the first hour (Table~\ref{tab:eff_halfspread}, Fig.~\ref{fig:eff_halfspread}).

The worst moment is the very first minute. There, every non-sports category
charges a median half-spread of 12 to 16 cents, while sports charges 1.5. On a
contract that ultimately pays either zero or one dollar, paying twelve to sixteen
cents for a single share is a striking cost, and the gap between sports and
everyone else is at its widest at the instant a market opens.

Then it closes quickly. Within the 1--6~minute window, non-sports costs have
roughly halved. By 30--60~minutes, every non-sports category is within a factor
of two of the sports value. By the one-to-three-hour mark, they have essentially
converged. The economic penalty for being early is therefore real but
\emph{concentrated in the opening minutes}, not smeared across the whole genesis
day. (A few non-monotone cells in monetary policy and economy are small-sample
effects, where individual buckets draw on fewer than fifty markets.)

Sports, once again, is flat: it begins at the tick floor and stays there. It has
no liquidity-formation problem to solve. The other categories spend their first
hour solving exactly that problem, and the takers who trade during that hour pay
for the privilege.

\subsection{Where the Cost Goes: The Central Dissociation (RQ3)}
\label{sec:rq3}

So far we have measured how much early trading costs. The final question is what that cost actually \emph{is}, and this is where the paper's main result appears.

\paragraph{The intuition.}
When a taker pays an effective half-spread, that payment divides into two parts.
One part is compensation to the liquidity provider for standing ready to trade;
the maker keeps it, and we call it the \emph{realised half-spread}. The other
part is the price moving against the maker right after the trade, because the
trade turned out to carry information the market then absorbed; we call that
\emph{price impact}. A compact summary of the split is the \emph{R/E ratio}: the
share of the taker's cost that the maker gets to keep (realised divided by
effective). An R/E near 1.0 means early trades were essentially
uninformative, the maker pockets almost the whole spread. A low R/E means early
trades moved the price, most of what the taker paid was really the market
learning something.

\begin{figure}[h!]
  \centering
  \setlength{\tabcolsep}{1pt}\renewcommand{\arraystretch}{0}%
  \begin{tabular}{@{}cc@{}}
    \includegraphics[width=.42\textwidth]{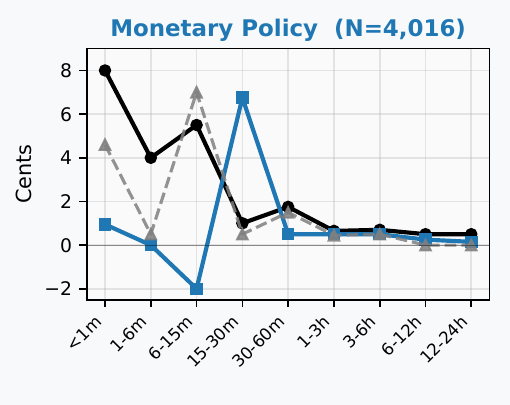} &
    \includegraphics[width=.42\textwidth]{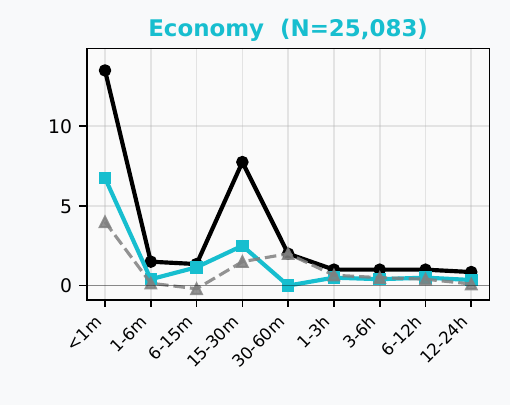} \\
    \includegraphics[width=.42\textwidth]{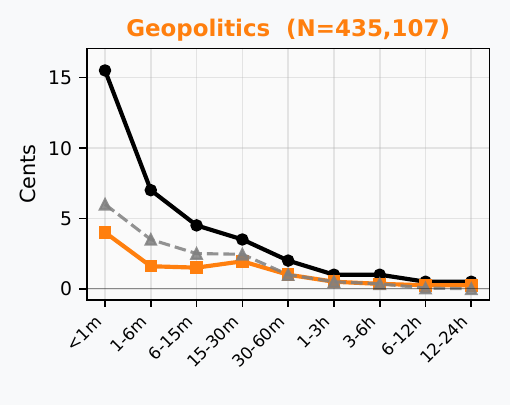} &
    \includegraphics[width=.42\textwidth]{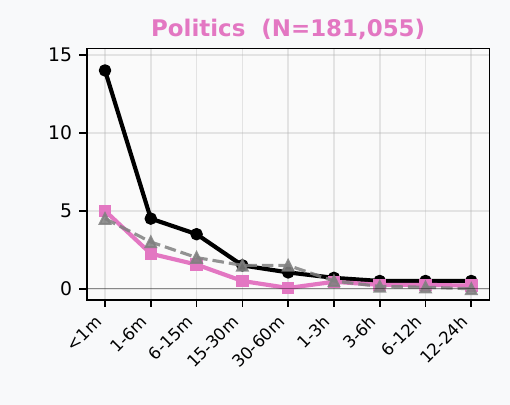} \\
    \includegraphics[width=.42\textwidth]{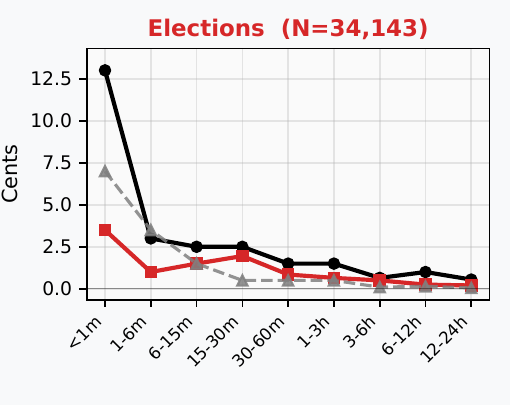} &
    \includegraphics[width=.42\textwidth]{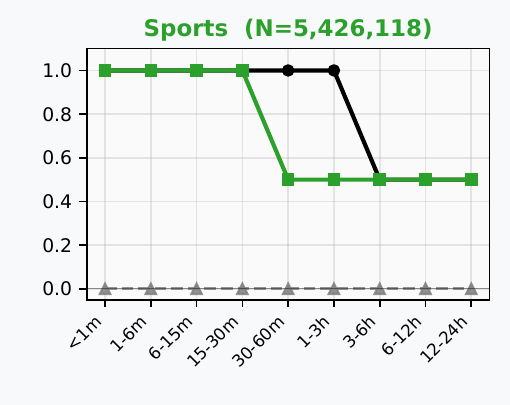} \\
    \includegraphics[width=.42\textwidth]{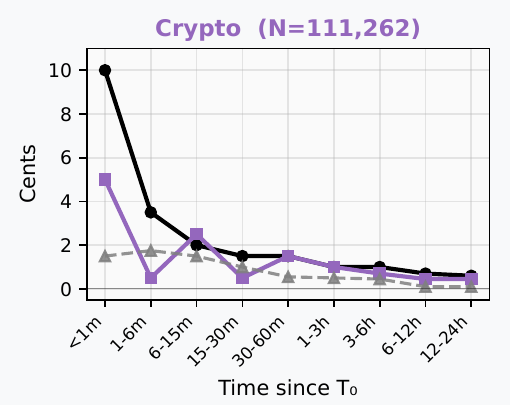} &
    \includegraphics[width=.42\textwidth]{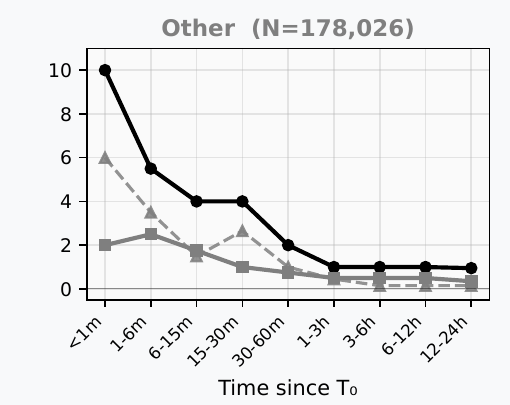} \\
  \end{tabular}\\[2pt]
  \includegraphics[width=.6\textwidth]{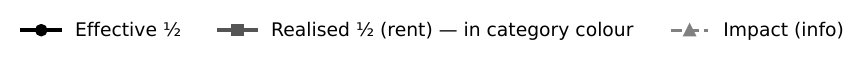}
  \caption{Effective half-spread decomposed into realised half-spread and half
  price impact across nine time buckets, by category. Lines are category-level
  medians; adjustment horizon $\tau = 1$h; Type~A markets.}
  \label{fig:decomposition}
\end{figure}

\paragraph{Method, briefly.}
We sign each trade with the Lee and Ready (1991) quote rule, a trade above the
midpoint is a buy, below it a sell, and simply drop the small share of trades
that land exactly on the midpoint (2.8--4.8\%, Table~\ref{tab:midtouch}). We
measure the split over the first six minutes after $T_0$, letting the midpoint
adjust for one hour ($\tau = 1$h, Table~\ref{tab:decomposition},
Fig.~\ref{fig:decomposition}).

\paragraph{The result is not what a single-mechanism story predicts.}
If wider spreads simply meant more informed trading, the cost ranking and the
price-impact ranking would line up. They do not. Sports pays 1.0~\textcent,
keeps 1.0~\textcent, and shows zero median price impact, for an R/E of 1.00:
early sports trades carry no information the market later incorporates.
Geopolitics, politics, elections, and other are the mirror image, with R/E ratios
of 0.25, 0.35, 0.29, and 0.33, most of what their takers pay is the price moving,
not maker rent. Economy is the striking anomaly: it opens with one of the widest
spreads in the whole sample, yet its makers keep most of it (R/E~$=0.86$). In
\emph{composition} economy looks like sports, even though in \emph{cost level} it
sits at the opposite extreme. Crypto is intermediate (0.54), and monetary policy
posts the lowest ratio (0.15) but rests on only thirty-four markets and should be
read as suggestive.

\begin{table}[h!]
  \centering
  \caption{Mid-touch rate by category. $N_{\mathrm{mid}}$ trades execute exactly
  at the prevailing midpoint and are excluded from the decomposition.}
  \label{tab:midtouch}
  \begin{tabular}{lrrr}
    \toprule
    Category & $N$ & $N_{\mathrm{mid}}$ & \% mid \\
    \midrule
    Monetary policy & 7{,}254        & 210       & 2.89\% \\
    Economy         & 34{,}256       & 1{,}316   & 3.84\% \\
    Geopolitics     & 522{,}427      & 18{,}108  & 3.47\% \\
    Politics        & 214{,}438      & 8{,}020   & 3.74\% \\
    Elections       & 58{,}866       & 1{,}762   & 2.99\% \\
    Sports          & 10{,}962{,}722 & 465{,}776 & 4.25\% \\
    Crypto          & 143{,}945      & 6{,}842   & 4.75\% \\
    Other           & 258{,}282      & 7{,}207   & 2.79\% \\
    \bottomrule
  \end{tabular}
\end{table}

\begin{table}[h!]
  \centering
  \caption{Spread decomposition (\textcent) at $\tau = 1$h, first six minutes,
  Type~A. Components are category-level medians computed independently, so they
  need not sum to the effective half-spread; the identity holds trade-by-trade.}
  \label{tab:decomposition}
  \small\setlength{\tabcolsep}{4pt}
  \begin{tabular}{lrrrrrrl}
    \toprule
    Category & $N$ & Eff.\ \textonehalf & Realised & Impact & R/E & \% pos. & P25--P75 \\
    \midrule
    Monetary policy & 34       & 5.00  & 0.73 & 4.30 & 0.15 & 55.9\% & $[-5.75,+11.50]$ \\
    Economy         & 221      & 3.50  & 3.00 & 2.00 & 0.86 & 82.4\% & $[+0.25,+10.00]$ \\
    Geopolitics     & 1{,}864  & 12.00 & 3.00 & 5.00 & 0.25 & 67.7\% & $[-0.50,+12.50]$ \\
    Politics        & 1{,}021  & 10.00 & 3.50 & 4.00 & 0.35 & 67.6\% & $[-1.50,+12.50]$ \\
    Elections       & 981      & 5.00  & 1.45 & 3.50 & 0.29 & 67.4\% & $[-1.00,+4.50]$  \\
    Sports          & 48{,}908 & 1.00  & 1.00 & 0.00 & 1.00 & 67.1\% & $[-0.50,+2.50]$  \\
    Crypto          & 677      & 6.50  & 3.50 & 1.50 & 0.54 & 67.7\% & $[-2.00,+16.50]$ \\
    Other           & 2{,}045  & 7.50  & 2.50 & 3.50 & 0.33 & 68.4\% & $[-1.50,+11.50]$ \\
    \bottomrule
  \end{tabular}
\end{table}

\paragraph{This is the dissociation, and it is the central finding.}
Rank the categories by how expensive they are to enter (RQ1), then rank them by
how much their early trades move the price (RQ3), and the two orderings disagree.
Sports and economy both let the maker keep most of the spread, yet sit at opposite
ends of the cost scale. Geopolitics, politics, elections, and other give most of
the spread back as price impact, at differing cost levels of their own. How costly
a market is to enter and how informative its early trades are turn out to be
\emph{two separate properties of a category, not two readings of the same thing.}

\begin{table}[h!]
  \centering
  \caption{Distribution of realised half-spread (\textcent) at $\tau = 1$h, first
  six minutes, Type~A.}
  \label{tab:realised_dist}
  \small\setlength{\tabcolsep}{5pt}
  \begin{tabular}{lrrrrrrr}
    \toprule
    Category & $N$ & P10 & P25 & P50 & P75 & P90 & \% neg. \\
    \midrule
    Monetary policy & 34       & $-10.40$ & $-5.75$ & 0.73 & 11.50 & 18.00 & 38.2\% \\
    Economy         & 221      & $-0.50$  & 0.25    & 3.00 & 10.00 & 20.50 & 15.8\% \\
    Geopolitics     & 1{,}864  & $-5.50$  & $-0.50$ & 3.00 & 12.50 & 29.50 & 29.7\% \\
    Politics        & 1{,}021  & $-12.00$ & $-1.50$ & 3.50 & 12.50 & 30.50 & 31.9\% \\
    Elections       & 981      & $-2.00$  & $-1.00$ & 1.45 & 4.50  & 19.50 & 30.2\% \\
    Sports          & 48{,}908 & $-4.00$  & $-0.50$ & 1.00 & 2.50  & 9.50  & 27.6\% \\
    Crypto          & 677      & $-13.50$ & $-2.00$ & 3.50 & 16.50 & 37.50 & 30.1\% \\
    Other           & 2{,}045  & $-7.50$  & $-1.50$ & 2.50 & 11.50 & 26.30 & 30.9\% \\
    \bottomrule
  \end{tabular}
\end{table}

One caveat keeps the claim honest. These are medians over wide distributions. The
realised half-spread is positive at the median in every category, but its lower
quartile is negative in all categories except economy, and between 16 and 38
percent of trades show a negative realised half-spread at the one-hour horizon
(Table~\ref{tab:realised_dist}). Because trade direction is inferred, and because
the ``future'' midpoint absorbs whatever happened to move the market over the
following hour, the R/E ratio describes post-trade midpoint behaviour rather than
cleanly isolating informed trading. The dissociation itself, however, is robust to
these caveats: the orderings disagree regardless of how the components are read.

\section{Conclusion}
\label{sec:conclusion}
We examined what it costs to be among the first to trade a Polymarket contract,
and how that cost changes over a market's first day, across roughly 160{,}000
markets grouped into eight kinds of events.

The type of event matters from the very start. In sports, the opening orders sit
close to a sensible price and there are plenty of them, so the first trader pays
little; in every other category the orders are there but sit well away from where
the market soon trades, so the first trader pays far more, several times more in
economy than in sports. That cost then drops quickly, and by the end of the first
hour most of it is gone. Being early is expensive, but mainly for a few minutes.

What that cost is made of is the more surprising part. Some of it is simply the
market-maker's reward for offering to trade; the rest is the price reacting to the
trade, as though the trade revealed something. Separating the two shows that the
categories most expensive to enter are not the ones whose early trades move the
price most. Sports and economy sit at opposite ends of the cost scale, yet in both
the maker keeps nearly all of what the trader pays; in politics and geopolitics,
much of the cost is instead the price reacting. A market's entry cost, then, says
little about how informative its first trades are, the two are different things.

The event categories are, in the end, a convenient label for deeper differences.
Sports contracts do not form their prices in isolation: they sit alongside mature
betting exchanges and bookmakers, so a reference price exists from the moment the
contract opens, and a reading consistent with our numbers is that sports opens
tight and shows no drift because its price discovery has largely happened
elsewhere. The categories that open wide and move afterwards have no such external
anchor. What separates the categories may then be less the subject matter than
whether an event is scheduled, how much external information is available, and how
mature the surrounding market is, with the labels standing in for these underlying
axes. Economy is the reminder that the two properties are separate: its events are
largely scheduled public releases, so early takers are rarely better informed, and
adverse selection stays low even though its opening spread is among the widest.

Our sample ends deliberately in a fee-free environment, one day before Fee
Structure V2 took the platform to taker fees funding maker rebates. Because that
change pays makers only on filled orders, it sharpens the incentive to quote close
to fair value at the open, so a natural prediction is that rebates should compress
opening spreads and push the R/E ratio upward, most visibly in the categories that
currently open widest. Whether the dissociation survives that shift is a question
our sample cannot answer, and a natural target for work on the post-fee platform.

The same price or volume figure carries different information depending on where and when it is observed: a cheap, liquid sports market and an expensive, thin geopolitics one are not comparable at face value, and neither is a market in its first minutes and the same market an hour later. Studies that treat Polymarket prices as probabilities, or volume as attention, therefore risk reading a microstructure difference as a difference in forecast quality or public interest.

\bibliographystyle{splncs04}
\bibliography{ref}

\appendix

\section{Plots and Tables}

\begin{table}[h!]
  \centering
  \caption{First-trade execution ratio by category. \% $\approx 1.0$ is the share
  of first trades at the posted best quote; \% $<0.85$ executes substantially
  inside the spread.}
  \label{tab:exec_ratio}
  \begin{tabular}{lrrrrrr}
    \toprule
    Category & $N$ & Median & P25 & P75 & \% $\approx 1.0$ & \% $<0.85$ \\
    \midrule
    Monetary policy & 192      & 1.00 & 0.909 & 1.00 & 77.6\% & 21.9\% \\
    Economy         & 305      & 1.00 & 0.969 & 1.00 & 80.0\% & 18.4\% \\
    Geopolitics     & 1{,}811  & 1.00 & 0.967 & 1.00 & 81.2\% & 17.5\% \\
    Politics        & 734      & 1.00 & 0.956 & 1.00 & 80.4\% & 18.1\% \\
    Elections       & 1{,}076  & 1.00 & 0.961 & 1.00 & 83.0\% & 15.6\% \\
    Sports          & 45{,}838 & 1.00 & 1.000 & 1.00 & 82.6\% & 15.9\% \\
    Crypto          & 881      & 1.00 & 0.870 & 1.00 & 75.7\% & 23.2\% \\
    Other           & 2{,}498  & 1.00 & 0.953 & 1.00 & 81.6\% & 17.6\% \\
    \bottomrule
  \end{tabular}
\end{table}

\begin{table}[h!]
  \centering
  \caption{Median effective half-spread paid (\textcent) by time bucket and
  category (full sample). MonPol = monetary policy; Geo = geopolitics.}
  \label{tab:eff_halfspread}
  \small\setlength{\tabcolsep}{4pt}
  \begin{tabular}{lrrrrrrrr}
    \toprule
    Bin & MonPol & Economy & Geo & Politics & Elections & Sports & Crypto & Other \\
    \midrule
    $<$1m   & 14.50 & 12.00 & 16.00 & 13.50 & 13.50 & 1.50 & 12.50 & 14.00 \\
    1--6m   & 6.00  & 3.15  & 5.00  & 5.25  & 4.00  & 1.00 & 4.50  & 6.50  \\
    6--15m  & 7.50  & 3.50  & 6.00  & 3.50  & 3.00  & 1.00 & 2.50  & 4.50  \\
    15--30m & 2.50  & 6.25  & 4.00  & 2.00  & 2.50  & 1.00 & 1.50  & 4.00  \\
    30--60m & 1.50  & 1.50  & 2.50  & 1.15  & 1.50  & 1.50 & 1.50  & 2.00  \\
    1--3h   & 1.00  & 1.50  & 1.00  & 0.80  & 2.00  & 1.00 & 1.00  & 1.00  \\
    3--6h   & 0.95  & 1.00  & 0.90  & 0.50  & 1.00  & 1.00 & 1.00  & 1.00  \\
    6--12h  & 0.50  & 1.00  & 0.50  & 0.50  & 1.00  & 1.00 & 0.65  & 1.00  \\
    12--24h & 0.50  & 0.85  & 0.50  & 0.50  & 0.50  & 1.00 & 0.55  & 0.90  \\
    \bottomrule
  \end{tabular}
\end{table}

\begin{figure}[t]
  \centering
    \setlength{\tabcolsep}{1pt}\renewcommand{\arraystretch}{0}%
  \begin{tabular}{@{}cc@{}}
    \includegraphics[width=.42\textwidth]{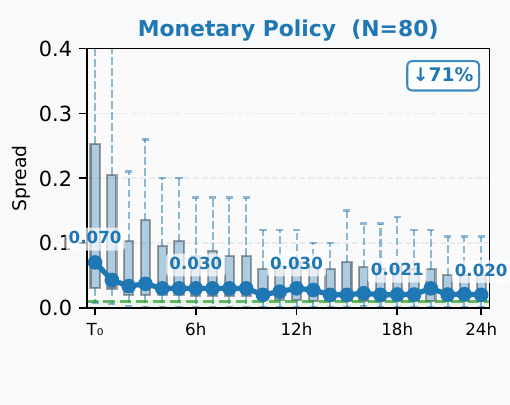} &
    \includegraphics[width=.42\textwidth]{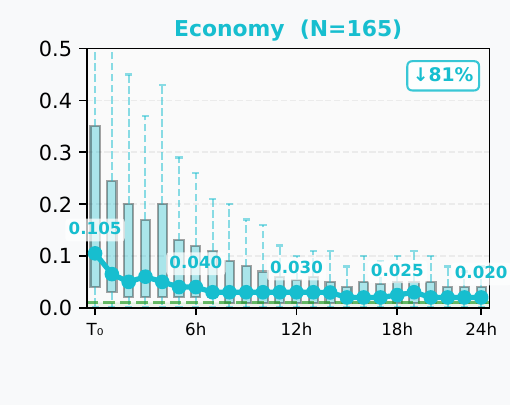} \\
    \includegraphics[width=.42\textwidth]{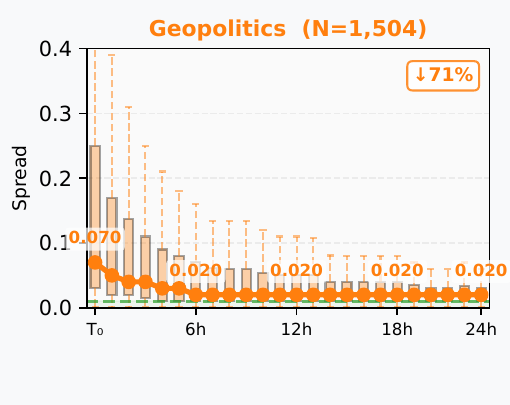} &
    \includegraphics[width=.42\textwidth]{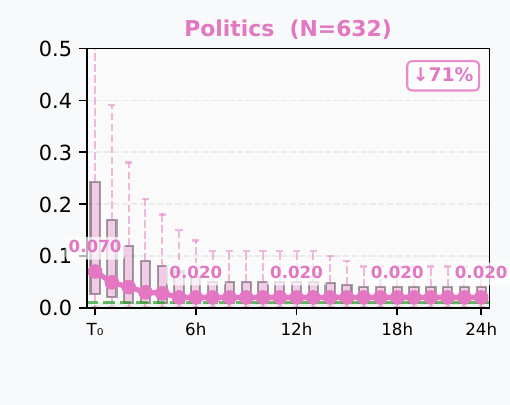} \\
    \includegraphics[width=.42\textwidth]{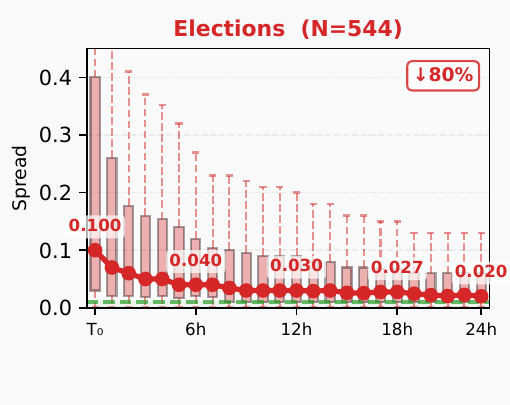} &
    \includegraphics[width=.42\textwidth]{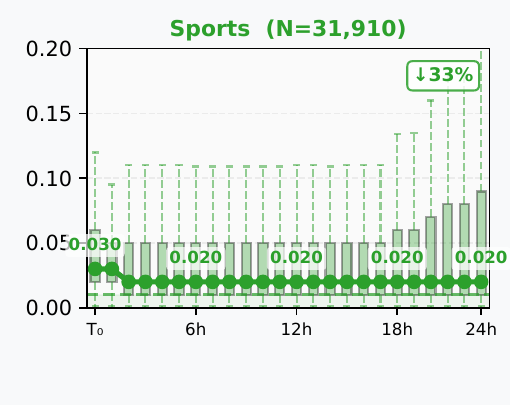} \\
    \includegraphics[width=.42\textwidth]{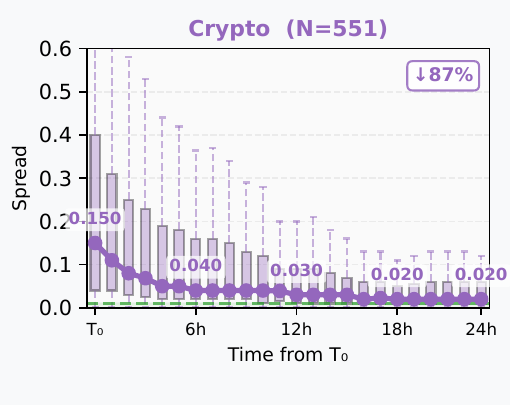} &
    \includegraphics[width=.42\textwidth]{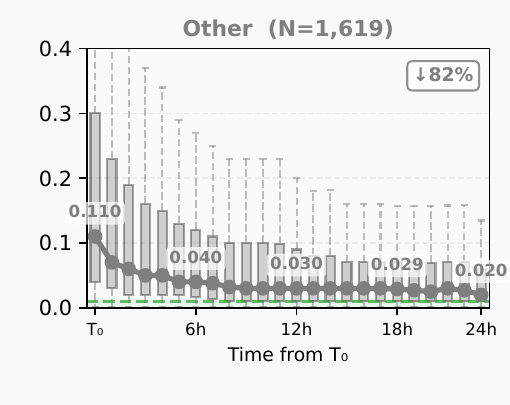} \\
  \end{tabular}\\[2pt]
  \includegraphics[width=.5\textwidth]{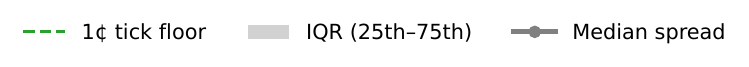}
  \caption{Bid--ask convergence from $T_0$ by category (Type~A markets, baseline
  threshold). Conventions as in Fig.~\ref{fig:convergence_full}.}
  \label{fig:convergence_typea}
\end{figure}
\begin{figure}[t]
  \centering
  \setlength{\tabcolsep}{1pt}\renewcommand{\arraystretch}{0}%
  \begin{tabular}{@{}cc@{}}
    \includegraphics[width=.42\textwidth]{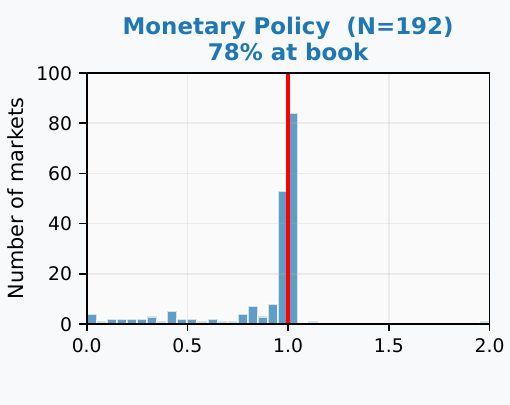} &
    \includegraphics[width=.42\textwidth]{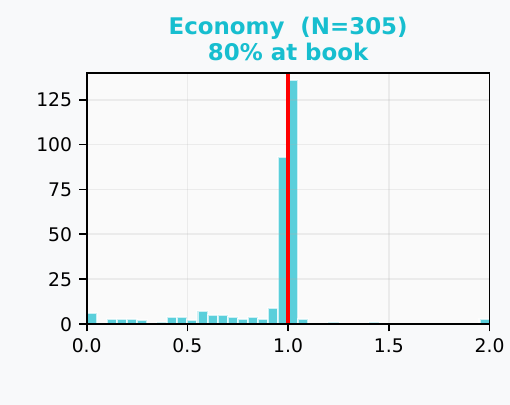} \\
    \includegraphics[width=.42\textwidth]{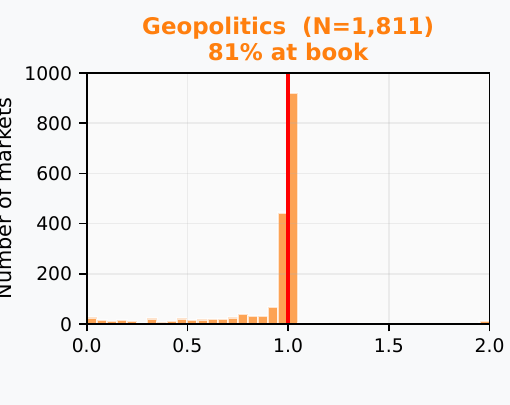} &
    \includegraphics[width=.42\textwidth]{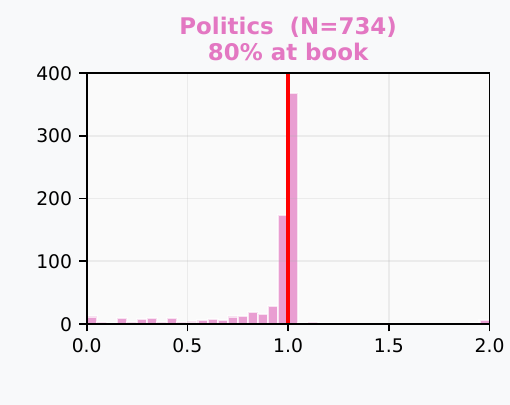} \\
    \includegraphics[width=.42\textwidth]{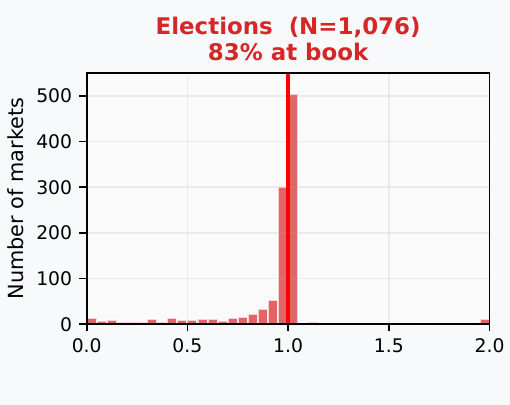} &
    \includegraphics[width=.42\textwidth]{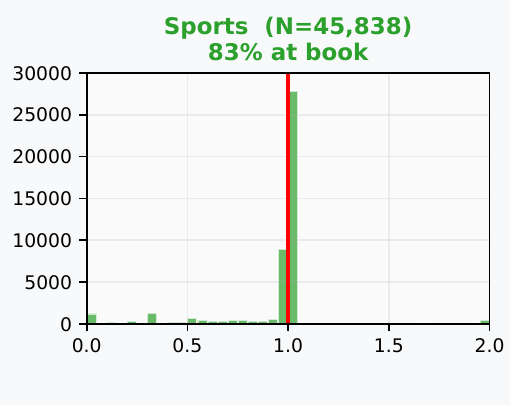} \\
    \includegraphics[width=.42\textwidth]{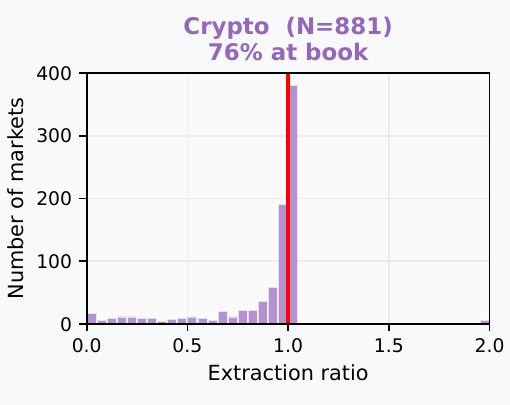} &
    \includegraphics[width=.42\textwidth]{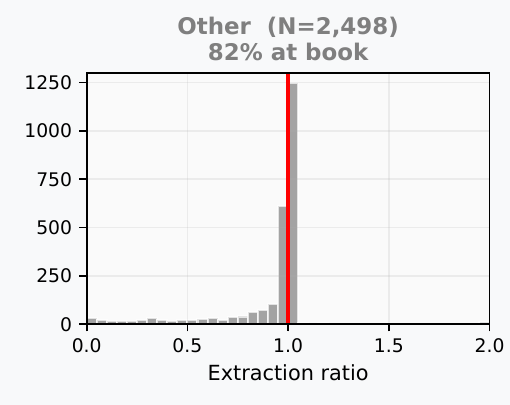} \\
  \end{tabular}\\[2pt]
  \includegraphics[width=.45\textwidth]{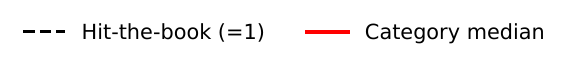}
  \caption{First-trade execution ratio at $T_0$ by category. The dashed line marks
  the hit-the-book threshold at 1.00 and the solid line the median.}
  \label{fig:exec_ratio}
\end{figure}

\end{document}